# Interfacial Engineering of Anisotropic Magnetotransport in Non-Collinear Antiferromagnet-Based $IrMn_3$/Py and $IrMn_3$/Au Bilayers

Monalisa Cavalcante[1,2], José Laurentino[1,2], Outmane Oubram[2,3], Johanna Gil[4], Juan Marcos Marín-Ramírez[4], Oscar Arnache[4], and José Holanda[1,2,5,6,7,*]

[1]Group of Optoelectronics and Spintronics, Universidade Federal Rural de Pernambuco, 54518-430, Cabo de Santo Agostinho, Pernambuco, Brazil

[2]Programa de Pós-Graduação em Engenharia Física, Universidade Federal Rural de Pernambuco, 54518-430, Cabo de Santo Agostinho, Pernambuco, Brazil

[3]Facultad de Ciencias Químicas e Ingenierías, Universidad Autónoma del Estado de Morelos, Av. Universidad 1001, Col. Chamilpa 62209, Cuernavaca, Morelos, México.

[4]Estado Sólido, Instituto de Física, Facultad de Ciencias Exactas y Naturales, Universidad de Antioquia UdeA, Calle 70 No. 52-21, 050010 Medellín, Colombia

[5]Unidade Acadêmica do Cabo de Santo Agostinho, Universidade Federal Rural de Pernambuco, 54518-430, Cabo de Santo Agostinho, Pernambuco, Brazil

[6]Programa de Pós-Graduação em Física Aplicada, Universidade Federal Rural de Pernambuco, 52171-900, Recife, Pernambuco, Brazil

[7]Programa de Pós Graduação em Tecnologias Energéticas e Nucleares (Proten), Universidade Federal de Pernambuco, Recife, 50740-545, PE, Brazil

## Abstract

The interplay between antiferromagnetic order, interfacial coupling, and anisotropic magnetotransport offers opportunities to control the electrical properties of metallic heterostructures. Here, we compare the structural, magnetic, and transport properties of $IrMn_3$ (20 nm)/Py (10 nm) and $IrMn_3$ (20 nm)/Au (10 nm). X-ray diffraction identifies the MgO(200) and $IrMn_3$(200) reflections, while high-resolution transmission electron microscopy reveals the $IrMn_3$/Py interface. Magnetic measurements show exchange bias in the Py-containing structure, reaching approximately 62 Oe at low temperatures and decreasing toward zero near 380 K. Magnetotransport measurements, performed with a 1 mA DC current along [010], reveal low-field resistance peaks of approximately 0.8% for $IrMn_3$/Py and 0.55% for $IrMn_3$/Au, together with crystallographic-direction-dependent magnetoresistance and twofold angular symmetry. Despite this common symmetry, the structures exhibit distinct directional responses and modulation amplitudes, demonstrating the influence of interfacial configuration on the magnitude and anisotropy of electrical transport. These results highlight $IrMn_3$-based heterostructures as promising platforms for engineering tunable spintronic functionalities.

Keywords: $IrMn_3$; permalloy; antiferromagnets; exchange bias; magnetoresistance; anisotropic magnetotransport; interface engineering.

# 1. INTRODUCTION

The interplay between antiferromagnetic ordering, interfacial exchange interactions, and anisotropic electrical transport has become an important subject in spintronics. Metallic heterostructures combining antiferromagnetic and ferromagnetic layers provide a platform for examining how interfacial magnetic coupling modifies magnetic reversal and spin-dependent transport [1-5]. Such systems are relevant to magnetic sensing and to the development of devices in which the electrical response is controlled by magnetic-field magnitude and orientation [6-10]. Antiferromagnets are attractive for spintronic applications because their magnetic sublattices can compensate macroscopically while sustaining robust magnetic order [11-16]. Their small stray fields, characteristic ordering temperatures, and unconventional spin-transport properties distinguish them from conventional ferromagnets [17-22]. In non-collinear antiferromagnets, the geometry and symmetry of the magnetic sublattices can enable transport phenomena and spin–orbit responses that differ from those of collinear magnetic systems [23-29]. $IrMn_3$ is a particularly relevant non-collinear antiferromagnet. Its triangular magnetic structure in the chemically ordered $L1_2$ phase is commonly described by three Mn sublattices whose moments form an approximately 120° arrangement [30-34]. Together with strong spin–orbit coupling and compatibility with metallic thin-film growth, this structure makes $IrMn_3$ a useful material for investigating the relationship between antiferromagnetic symmetry, interfacial coupling, and electrical transport. The magnetic structure depends on the crystallographic and chemical order of the alloy, and therefore should not be generalized across all $IrMn_3$ phases [2, 3, 16–18].

When $IrMn_3$ is coupled to a ferromagnet such as permalloy (Py), interfacial exchange interactions can produce exchange bias and modify the magnetic reversal process. Exchange bias is manifested by a horizontal displacement of the ferromagnetic hysteresis loop and provides evidence of an interfacial magnetic interaction. Its temperature dependence reflects the thermal stability of the interfacial configuration responsible for the unidirectional anisotropy. In contrast, an $IrMn_3$/Au configuration replaces the ferromagnetic component with a nonmagnetic metallic layer, providing a useful comparison for assessing how the interface composition affects magnetotransport [4, 10–15]. Magnetoresistance measurements are particularly useful for probing these effects because they reveal changes in electrical resistance as a function of magnetic field, crystallographic direction, and angular configuration. A twofold angular dependence may indicate an anisotropic contribution to transport, but its observation alone is insufficient to distinguish among anisotropic magnetoresistance, spin Hall magnetoresistance, proximity-related effects, or other mechanisms. A careful comparison of field-dependent and angular-dependent measurements is therefore required [5–7, 22–29, 30–38].

In this work, we analyze the structural, magnetic, and electrical transport results presented in Figs. 1–4. Fig. 1 establishes the structural context of the MgO/$IrMn_3$/Py and MgO/$IrMn_3$/Au stack and illustrates the non-collinear spin arrangement of $IrMn_3$. Fig. 2 demonstrates exchange bias in the $IrMn_3$/Py-based structure and its temperature dependence. Figs. 3 and 4 compare the low-field, high-field directional, and angular magnetoresistance responses of the $IrMn_3$/Py and $IrMn_3$/Au samples, respectively. The central objective is to identify the common anisotropic transport signatures and the differences in their amplitudes and directional dependence, within the framework of established antiferromagnetic and magnetotransport phenomena. The results reveal that the interfacial structure plays a key role in determining the magnitude and anisotropic character of the electrical response, establishing non-collinear antiferromagnetic $IrMn_3$ as a promising platform for engineering tunable spintronic functionalities.

## 2. EXPERIMENTAL METHODS

The structural and magnetic characterizations presented in Figs. 1 and 2 concern the MgO/$IrMn_3$/Py and MgO/$IrMn_3$/Au heterostructures. The magnetotransport comparison, in turn, focuses on $IrMn_3$ (20 nm)/Py (10 nm) and $IrMn_3$ (20 nm)/Au (10 nm) bilayers. In the Py-containing heterostructure, MgO(100) serves as the crystalline substrate, $IrMn_3$ acts as the non-collinear antiferromagnetic layer, and Py ($Ni_{80}Fe_{20}$) constitutes the ferromagnetic layer. In the corresponding Au-containing heterostructure, Au replaces Py, serving as a non-ferromagnetic metallic layer. All multilayers were fabricated by cathodic magnetron sputtering, with the $IrMn_3$ films deposited at a substrate temperature of 570 °C, followed by Py or Au deposition at room temperature. The deposition processes were performed under a base pressure of approximately $1 \times 10^{-7}$ Torr and an argon working pressure of 3 mTorr.

The magnetotransport data in Fig. 3 correspond to $IrMn_3$ (20 nm)/Py (10 nm), whereas Fig. 4 corresponds to $IrMn_3$ (20 nm)/Au (10 nm). The electrical-contact geometry and measurement configuration were identical for the two samples. A four-probe configuration was used, with a 4-mm separation between the two outer current-injection contacts and a 2-mm separation between the two inner voltage contacts. The DC current was 1 mA and was applied along the crystallographic [010] direction in both samples. The reference resistances were $R_0 = 220\ \Omega$ for $IrMn_3$/Py and $R_0 = 150\ \Omega$ for $IrMn_3$/Au; both values were measured at zero applied magnetic field using the same four-probe geometry. The structural characterization was performed using X-ray diffraction (XRD) and cross-sectional high-resolution transmission electron microscopy (HRTEM). XRD was used to identify the crystalline reflections associated with the MgO substrate and $IrMn_3$ film. The reported $IrMn_3$ lattice parameter is $(0.377 \pm 0.001)$ nm [33]. HRTEM was used to examine the microstructural contrast across the $IrMn_3$/Py interface.

Magnetic hysteresis measurements were performed using a Physical Property Measurement System (PPMS) equipped with SQUID magnetometry. Normalized magnetization loops were acquired at 10 and 300 K. The room-temperature measurements followed field cooling from 390 K under an applied magnetic field of 40 kOe. The field was applied along the crystallographic directions [001], [010], and [100]. The exchange-bias field, $H_{EB}$, was evaluated from the horizontal displacement of the hysteresis loops. Its temperature dependence was used to estimate the blocking temperature, $T_B$. The electrical transport was characterized through low-field, high-field, and angular-dependent resistance measurements under a DC current of 1 mA applied along [010]. The low-field sweeps covered −240 to +240 Oe. High-field measurements extended to 40 kOe and were performed with the field along [001], [011], and [010]. Angular scans were acquired at 10, 20, and 40 kOe over a full 360° rotation. The electrical-contact geometry was identical for both samples: four-probe measurements with 4 mm between the outer current contacts and 2 mm between the inner voltage contacts. The angular reference was defined by $\theta = 0°$ along [010], parallel to the applied electrical current. The zero-field reference resistances were determined in the same four-probe configuration and were $R_0 = 220\ \Omega$ for $IrMn_3$ (20 nm)/Py (10 nm) and $R_0 = 150\ \Omega$ for $IrMn_3$ (20 nm)/Au (10 nm). The normalized magnetoresistance is expressed as $\Delta R/R_0 = [(R(H) - R_0)/R_0] \times 100\%$.

# 3. RESULTS AND DISCUSSION

## 3.1. Structural and crystallographic characterization

Fig. 1(a) schematically depicts the $MgO/IrMn_3/Py$ and $MgO/IrMn_3/Au$ multilayers and the crystallographic directions used to describe the $IrMn_3$ structure. The triangular spin arrangement is illustrated by three magnetic sublattices separated by approximately 120°. This non-collinear configuration provides the magnetic-symmetry context for interpreting the transport anisotropy investigated in the subsequent figures. The schematic should be understood as a representation of the characteristic spin structure; it is not a direct measurement of the spin orientation in the particular device during the transport experiments. The XRD pattern in Fig. 1(b) exhibits a strong MgO(200) reflection near $2\theta \approx 43°$ and an additional $IrMn_3(200)$ reflection near $2\theta \approx 49°$. These features identify crystalline contributions from the substrate and the $IrMn_3$ film. The HRTEM image in Fig. 1(c) resolves regions labeled Py and $IrMn_3$ and provides a cross-sectional view of their interface. This observation is relevant because the structural interface is the region in which the ferromagnetic and antiferromagnetic subsystems interact.

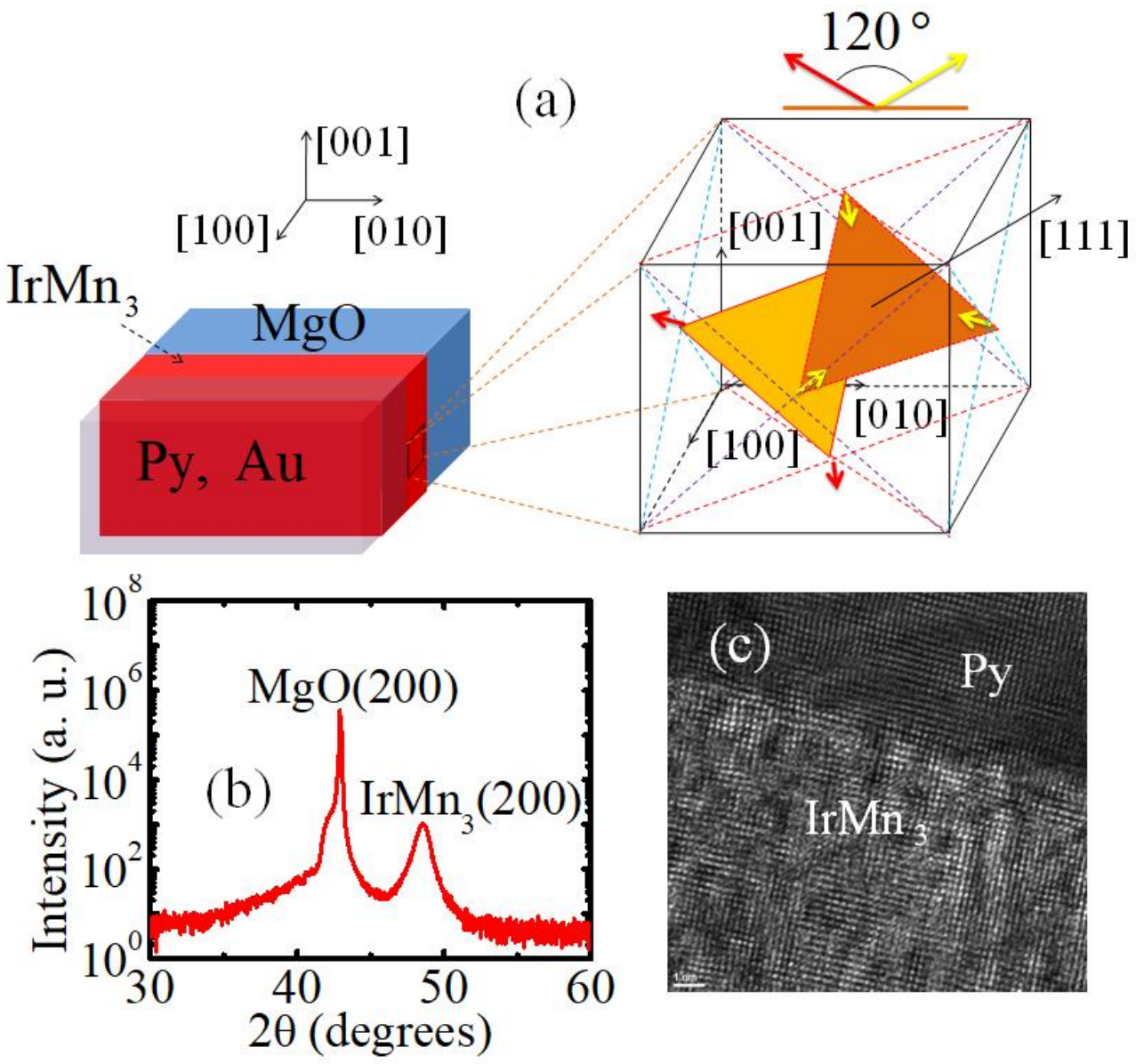

**Figure 1**: Structural and crystallographic characterization of the $MgO/IrMn_3/X$ heterostructure, where X = Py and Au. **(a)** Schematic representation of the bilayer and the triangular non-collinear magnetic structure of $IrMn_3$, with 120° arrangement of the Mn magnetic sublattices. **(b)** X-ray diffraction pattern showing the MgO(200) and $IrMn_3(200)$ reflections. **(c)** Cross-sectional HRTEM image showing the regions labeled Py and $IrMn_3$.

### 3.2. Temperature-dependent magnetic hysteresis and exchange bias

Figs. 2(a) and 2(b) show the normalized magnetization loops measured at 10 and 300 K, respectively. Both loops are horizontally displaced along the magnetic-field axis, which is consistent with exchange bias in the $IrMn_3$/Py-based heterostructure. The displacement is more pronounced at 10 K and substantially reduced at 300 K, indicating that the measurable interfacial exchange-bias contribution weakens as temperature increases [4, 10–15]. The temperature dependence of the exchange-bias field is shown in Fig. 2(c). $H_{EB}$ reaches approximately 62 Oe at low temperature and decreases progressively with increasing temperature, approaching zero near 380 K. This temperature is identified in the figure as the blocking temperature, $T_B \approx 380$ K. The result indicates that the interfacial magnetic configuration responsible for the measurable unidirectional anisotropy remains effective at room temperature but loses stability as the temperature approaches the blocking region [4, 12–15]. The blocking temperature should not be equated with the Néel temperature or the intrinsic ordering temperature of bulk $IrMn_3$. It characterizes the thermal stability of the exchange-bias configuration in the measured heterostructure. The persistence of a finite exchange-bias contribution at 300 K is relevant to the subsequent transport analysis because it establishes that the Py-containing sample has an interfacial magnetic coupling under room-temperature conditions [2, 4, 8].

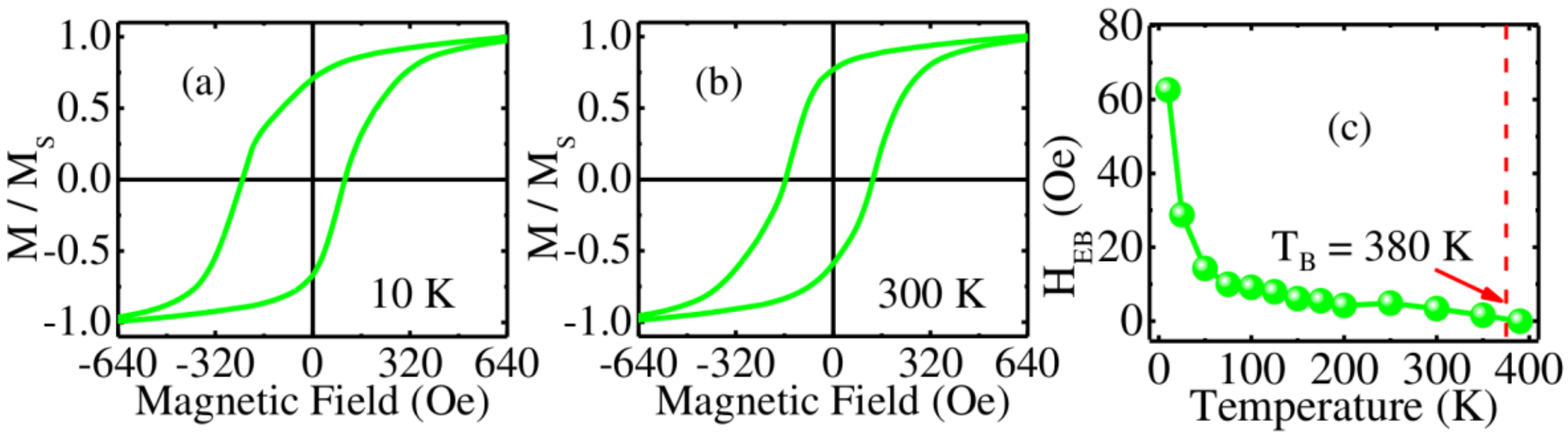

**Figure 2**: Temperature-dependent magnetic properties of the $IrMn_3$/Py-based heterostructure. **(a)** and **(b)** Normalized magnetization loops measured at 10 and 300 K, respectively, showing horizontal displacement associated with exchange bias. **(c)** Exchange-bias field as a function of temperature, decreasing toward zero near the blocking temperature $T_B \approx 380$ K.

### 3.3. Magnetoresistance of the $IrMn_3$/Py-based configuration

Fig. 3(a) presents $\Delta R/R_0$ as a function of magnetic field between −240 and +240 Oe. A narrow positive feature is centred near zero field and reaches approximately 0.8%. Away from the central region, the signal rapidly approaches values close to zero. The peak indicates that the electrical response is particularly sensitive to the magnetic-field configuration in the low-field region. The high-field directional measurements in Fig. 3(b), extending to 40 kOe, show markedly different responses for the three crystallographic directions. The [001] trace is negative and reaches approximately −0.8% at the upper end of the field range. The [010] trace is positive, with values around +0.7%, whereas the [011] response remains close to zero and becomes slightly negative with increasing field. The opposite signs for [001] and [010] demonstrate that the magnetoresistance depends strongly on the orientation of the applied field relative to the crystallographic axes.

Fig. 3(c) displays the angular dependence at 10, 20, and 40 kOe. The curves exhibit a twofold pattern, with maxima near 90° and 270° and minima near 0°, 180°, and 360°. The modulation amplitude increases with field. At 10 kOe, the extrema are approximately −0.55% and +0.4%; at 20 kOe, they approach −0.8% and +0.55%; and at 40 kOe, they reach approximately −0.9% and +0.6%. The angular positions of the extrema remain approximately fixed as the field changes, while the magnitude of the modulation increases. Together, the three panels establish a low-field feature, a strong crystallographic-direction dependence, and a field-enhanced twofold angular response for the Py-containing configuration. The twofold symmetry is consistent with an anisotropic magnetotransport contribution. Therefore, the experimental data indicate a complex magnetoresistive response that may arise from the interplay of anisotropic magnetoresistance (AMR), spin Hall magnetoresistance (SMR), proximity-induced effects, and other possible contributions [5–7, 22–27, 30, 31].

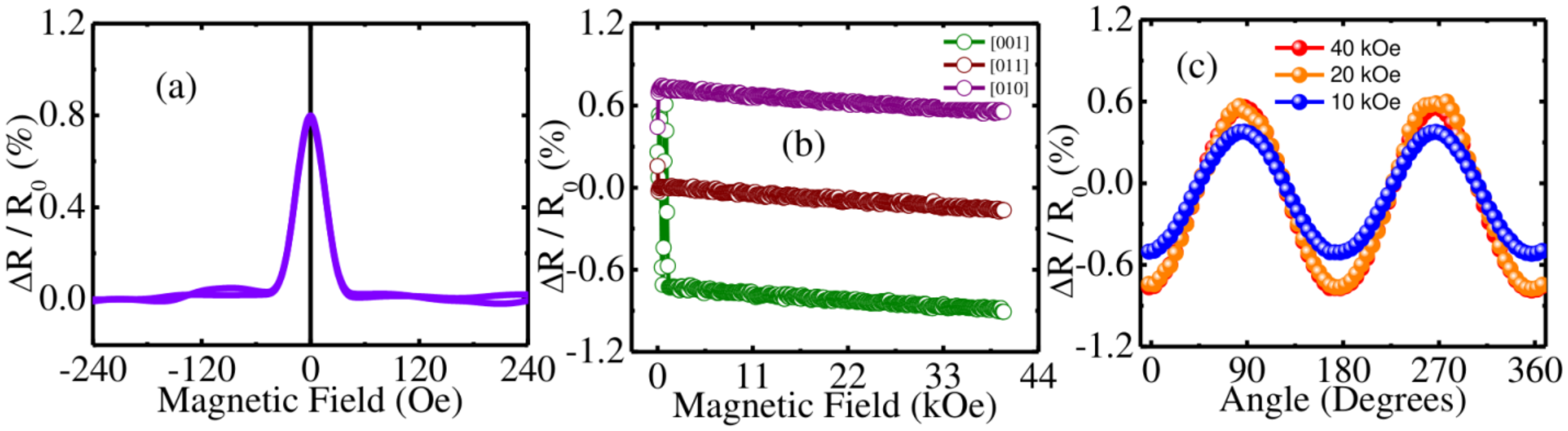

**Figure 3:** Magnetoresistance of the $IrMn_3$/Py-based configuration. **(a)** Relative resistance variation, $\Delta R/R_0$, measured between −240 and +240 Oe, showing a narrow positive feature near zero field with an amplitude of approximately 0.8%. **(b)** High-field response measured along [001], [011], and [010] up to 40 kOe. **(c)** Angular dependence measured at 10, 20, and 40 kOe, showing a twofold modulation.

### 3.4. Magnetoresistance of the $IrMn_3$/Au-based configuration

Fig. 4(a) presents the low-field magnetoresistance of the $IrMn_3$/Au-based configuration over the interval −240 to +240 Oe. A pronounced feature appears around zero field, reaching approximately 0.55%. The peak is narrower and more asymmetric in shape than a simple broad background response. Its amplitude is smaller than the approximately 0.8% feature observed in Fig. 3(a) for the Py-containing configuration. This comparison indicates that the low-field electrical response differs between the two interface configurations. The high-field measurements in Fig. 4(b) also reveal a dependence on crystallographic direction. The [001] response is negative and approaches approximately −0.7% at high field. The [011] trace evolves from values close to zero toward approximately −0.35%, while the [010] trace remains positive and decreases toward values close to zero at the upper end of the field interval. Compared with Fig. 3(b), the [011] response is more clearly separated from the other directional traces.

The angular magnetoresistance in Fig. 4(c), measured at 10, 20, and 40 kOe, exhibits a twofold symmetry similar to that of Fig. 3(c). Maxima occur near 90° and 270°, while minima are found near 180° and 360°. The modulation increases with applied field. At 10 kOe, the response is approximately between −0.2% and +0.2%; at 20 kOe, it reaches roughly −0.4% and +0.35%; and at 40 kOe, it approaches −0.45% and +0.4%. Thus, the angular response is retained but has a smaller amplitude than that observed for the Py-containing configuration. The persistence of a twofold angular pattern in the Au-based configuration shows that this symmetry is not exclusive to the presence of the ferromagnetic Py layer. At the same time, the smaller angular modulation and the different directional responses indicate that the interface configuration influences the magnitude and detailed field dependence of the electrical response. The experimental curves clearly demonstrate the observed difference between Figs. 3(c) and 4(c), providing evidence of the distinct contributions governing the magnetotransport behavior of the $IrMn_3$/Py and $IrMn_3$/Au heterostructures. [5–9, 22–27].

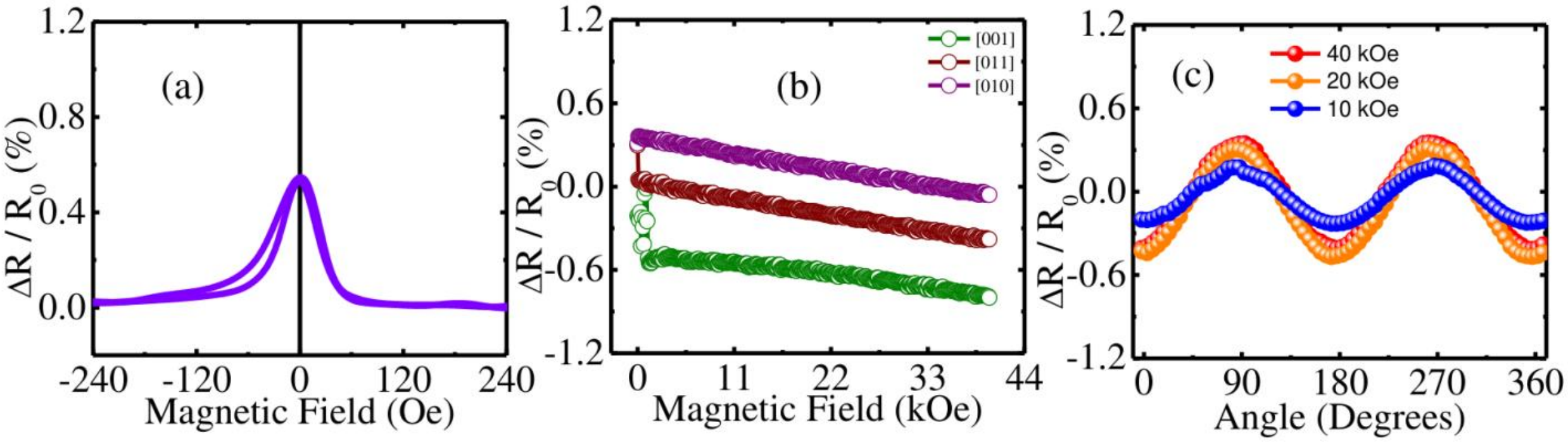

**Figure 4**: Magnetoresistance of the $IrMn_3$/Au-based configuration. **(a)** Relative resistance variation, $\Delta R/R_0$, measured between −240 and +240 Oe, showing a central feature of approximately 0.55%. **(b)** High-field response along [001], [011], and [010] up to 40 kOe. **(c)** Angular dependence measured at 10, 20, and 40 kOe, exhibiting a twofold symmetry with a smaller modulation amplitude than that in Fig. 3.

### 3.5. Comparative analysis of the two magnetotransport configurations

The comparison between Figs. 3 and 4 reveals both common and distinct features. First, both configurations exhibit a narrow low-field resistance feature centred near zero field. Its amplitude is approximately 0.8% in Fig. 3 and 0.55% in Fig. 4, indicating a reduced low-field response in the Au-based configuration. Second, both systems show a strong dependence on the crystallographic direction of the applied magnetic field, including a negative response along [001] and a positive contribution along [010]. The [011] response, however, differs more clearly between the two configurations. The measurements were carried out using identical four-probe contact geometries, current direction, and angular reference, while each sample was normalized to its own zero-field resistance. Third, both angular scans exhibit a twofold symmetry with extrema at similar angular positions. The main difference is the amplitude: the Py-containing configuration reaches an approximate peak-to-peak modulation of 1.5% at 40 kOe, whereas the Au-based configuration reaches approximately 0.85%. The common angular symmetry suggests that both configurations share an anisotropic transport signature, while the different amplitudes show that the electrical response is sensitive to the interface composition. The angular zero is defined along [010], parallel to the current direction.

The magnetic characterization in Fig. 2 provides an additional distinction for the Py-containing stack: it exhibits exchange bias with a blocking temperature near 380 K. This observation confirms the presence of a thermally stable interfacial exchange-bias contribution in samples. The results therefore support the interpretation in which interfacial composition modifies the magnitude and directional characteristics of magnetoresistance, while a twofold angular response is observed in both configurations. Since the electrical-contact geometry, current direction, angular reference, and zero-field normalization are common to both samples, the differences in the measured curves can be compared without invoking a change in measurement geometry. Although both systems preserve a similar twofold angular symmetry, they display distinct directional dependencies and modulation amplitudes. This contrast indicates that the interfacial architecture plays a decisive role in tailoring the magnitude and anisotropic features of the electrical response, underscoring the potential of non-collinear antiferromagnetic $IrMn_3$ for controlling and engineering tunable spintronic functionalities.

## 4. CONCLUSIONS

The structural, magnetic, and electrical measurements presented in this work demonstrate that $IrMn_3$-based heterostructures exhibit pronounced interfacial and anisotropic transport characteristics. XRD identifies the MgO(200) and $IrMn_3$(200) reflections, while HRTEM resolves the $IrMn_3$/Py interface in the multilayer structure. The magnetic hysteresis measurements reveal exchange bias in the Py-containing heterostructure, with an exchange-bias field of approximately 62 Oe at low temperature and a progressive reduction toward zero near a blocking temperature of 380 K. The magnetotransport measurements show a pronounced low-field resistance feature, a strong dependence on crystallographic field direction, and a twofold angular magnetoresistance in both the Py- and Au-based configurations. The low-field feature decreases from approximately 0.8% in the Py-containing configuration to approximately 0.55% in the Au-based configuration. At 40 kOe, the angular modulation is also larger in the Py-containing system than in the Au-based system. These differences demonstrate that the interface configuration influences the magnitude of the anisotropic electrical response. The observation of similar twofold angular symmetry in both configurations, together with their different magnetoresistance amplitudes and directional responses, provides evidence that interfacial engineering can modify magnetotransport without necessarily changing its overall angular symmetry. Despite sharing a common twofold angular symmetry, the two bilayers exhibit markedly different directional characteristics and angular response amplitudes. Such differences underscore the importance of interfacial engineering in governing the electrical transport behavior and its anisotropic character, positioning non-collinear antiferromagnetic $IrMn_3$ as a promising candidate for tailoring spin-dependent functionalities in next-generation spintronic architectures.

## ACKNOWLEDGEMENTS

This research was supported by Conselho Nacional de Desenvolvimento Científico e Tecnológico (CNPq) with Grant Number: 300631/2025-1, Coordenação de Aperfeiçoamento de Pessoal de Nível Superior (CAPES) with Grant Number: PROAP2026UFRPE, and Fundação de Amparo à Ciência e Tecnologia do Estado de Pernambuco (FACEPE) with Grant Number: APQ-1397-3.04/24. Outmane Oubram gratefully acknowledges the Sabbatical Year Grant provided by SECIHTI. Oscar Arnache acknowledges support by the Solid State Group (GES) at the University of Antioquia in the framework of the CODI Programmatic Project 2024-75673. Monalisa Cavalcante gratefully acknowledges the Academic Mobility Grant (AMD) awarded by FACEPE (Process No. AMD-0060-3.03/25). José Laurentino gratefully acknowledges the Academic Mobility Grant (AMD) awarded by FACEPE (Process No. AMD-0061-3.03/25). Both students, Monalisa Cavalcante and José Laurentino, would like to thank the Solid State Group (GES) at the University of Antioquia for their support during their stay there.

## CONTRIBUTIONS

Monalisa Cavalcante, José Laurentino, Johanna Gil, and Juan Marin performed and analyzed all experimental measurements. Monalisa Cavalcante and José Laurentino wrote the first draft of the manuscript. Outmane Oubram, Oscar Arnache, Axel Hoffmann (https://hoffmann.matse.illinois.edu/), and José Holanda reviewed and revised the manuscript, contributing to its improvement. The entire work was supervised by Outmane Oubram, Oscar Arnache, and José Holanda.

## CONFLICT OF INTEREST

The authors declare that they have no conflict of interest.

## DATA AVAILABILITY STATEMENT

Data will be made available on reasonable request.

## REFERENCES

[1] T. Jungwirth, X. Martí, P. Wadley, and J. Wunderlich, “Antiferromagnetic spintronics,” Nature Nanotechnology 11, 231–241 (2016). https://doi.org/10.1038/nnano.2016.18.

[2] A. Kohn, A. Kovács, R. Fan, G. J. McIntyre, R. C. C. Ward, and J. P. Goff, “The antiferromagnetic structures of $IrMn_3$ and their influence on exchange-bias,” Scientific Reports 3, 2412 (2013). https://doi.org/10.1038/srep02412.

[3] W. Zhang, W. Han, S.-H. Yang, Y. Sun, Y. Zhang, B. Yan, and S. S. P. Parkin, “Giant facet-dependent spin-orbit torque and spin Hall conductivity in the triangular antiferromagnet $IrMn_3$,” Science Advances 2, e1600759 (2016). https://doi.org/10.1126/sciadv.1600759.

[4] J. Nogués and I. K. Schuller, “Exchange bias,” Journal of Magnetism and Magnetic Materials 192, 203–232 (1999). https://doi.org/10.1016/S0304-8853(98)00266-2.

[5] T. R. McGuire and R. I. Potter, “Anisotropic magnetoresistance in ferromagnetic 3d alloys,” IEEE Transactions on Magnetics 11, 1018–1038 (1975). https://doi.org/10.1109/TMAG.1975.1058782.

[6] Y.-T. Chen, S. Takahashi, H. Nakayama, M. Althammer, S. T. B. Goennenwein, E. Saitoh, and G. E. W. Bauer, “Theory of spin Hall magnetoresistance,” Physical Review B 87, 144411 (2013). https://doi.org/10.1103/PhysRevB.87.144411.

[7] X. Zhou, L. Ma, Z. Shi, W. J. Fan, J.-G. Zheng, R. F. L. Evans, and S. M. Zhou, “Magnetotransport in metal/insulating-ferromagnet heterostructures: Spin Hall magnetoresistance or magnetic proximity effect,” Physical Review B 92, 060402(R) (2015). https://doi.org/10.1103/PhysRevB.92.060402.

[8] V. Baltz, A. Manchon, M. Tsoi, T. Moriyama, T. Ono, and Y. Tserkovnyak, “Antiferromagnetic spintronics,” Reviews of Modern Physics 90, 015005 (2018). https://doi.org/10.1103/RevModPhys.90.015005.

[9] J. Sinova, S. O. Valenzuela, J. Wunderlich, C. H. Back, and T. Jungwirth, “Spin Hall effects,” Reviews of Modern Physics 87, 1213–1260 (2015). https://doi.org/10.1103/RevModPhys.87.1213.

[10] W. H. Meiklejohn and C. P. Bean, “New magnetic anisotropy,” Physical Review 102, 1413–1414 (1956). https://doi.org/10.1103/PhysRev.102.1413.

[11] W. H. Meiklejohn and C. P. Bean, “New magnetic anisotropy,” Physical Review 105, 904–913 (1957). https://doi.org/10.1103/PhysRev.105.904.

[12] R. L. Stamps, “Mechanisms for exchange bias,” Journal of Physics D: Applied Physics 33, R247–R268 (2000). https://doi.org/10.1088/0022-3727/33/23/201.

[13] A. E. Berkowitz and K. Takano, “Exchange anisotropy—a review,” Journal of Magnetism and Magnetic Materials 200, 552–570 (1999). https://doi.org/10.1016/S0304-8853(99)00320-1.

[14] A. Hoffmann, and W. Zhang. Antiferromagnets for spintronics. Journal of Magnetism and Magnetic Materials 553, 169216 (2022). https://doi.org/10.1016/j.jmmm.2022.169216.

[15] T. Blachowicz and A. Ehrmann, “Exchange bias in thin films—An update,” Coatings 11, 122 (2021). https://doi.org/10.3390/coatings11020122.

[16] J. Holanda, “Enhancement of magnetic spin Hall angle by extrinsic surface roughness,” Applied Physics A 11, 1267 (2025).

[17] L. Hildever, T. Ferro, F. Estrada, J. Holanda, “Exploring the effects of ultraviolet radiation on the properties of $Fe_3O_4$/PANI nanostructures,” Next Materials 4, 100209 (2024).

[18] L. Hildever, T. Ferro, A. Dias, A. José, F. Estrada, J. Holanda, “Detecting magneto-optical interactions in nanostructures,” Journal of Material Science and Technology Research 11, 68–74 (2024).

[19] W. W. G. Silva, S. V. B. Degiorgi, J. Holanda, “Experimental Observation of a Magnetic Interfacial Effect,” Advanced Materials Interfaces 1, 2202143 (2023).

[20] W. W. G. Silva, J. Holanda, “One analytical approach of Rashba–Edelstein magnetoresistance in 2D materials,” The European Physical Journal B 96 (4), 47 (2023).

[21] J. Holanda, O. Alves Santos, J. B. S. Mendes, S. M. Rezende, “Spin-to-charge conversion and interface-induced spin Hall magnetoresistance in yttrium iron garnet/metallic bilayers,” Journal of Physics: Condensed Matter 33, 435803 (2021).

[22] J. Holanda, O. A. Santos, S. M. Rezende, “Thermal control of the intrinsic magnetic damping in a ferromagnetic metal,” Physical Review Applied 16, 014051 (2021).

[23] M. Arana, M. Gamino, A. B. Oliveira, J. Holanda, A. Azevedo, S. M. Rezende et al., “Unraveling intricate properties of exchange-coupled bilayers by means of broadband ferromagnetic resonance and spin pumping experiments,” Physical Review B 102 (10), 104405 (2020).

[21] A. Manchon et al., “Current-induced spin-orbit torques in ferromagnetic and antiferromagnetic systems,” Reviews of Modern Physics 91, 035004 (2019). https://doi.org/10.1103/RevModPhys.91.035004.

[22] H. Nakayama et al., “Spin Hall magnetoresistance induced by a nonequilibrium proximity effect,” Physical Review Letters 110, 206601 (2013). https://doi.org/10.1103/PhysRevLett.110.206601.

[23] M. Althammer et al., “Quantitative study of the spin Hall magnetoresistance in ferromagnetic insulator/normal metal hybrids,” Physical Review B 87, 224401 (2013). https://doi.org/10.1103/PhysRevB.87.224401.

[24] J. C. R. Vlietstra et al., “Spin-Hall magnetoresistance in a ferromagnetic insulator/normal metal bilayer,” Physical Review B 87, 184421 (2013). https://doi.org/10.1103/PhysRevB.87.184421.

[25] C. Hahn et al., “Comparative measurements of inverse spin Hall effects and magnetoresistance in YIG/Pt and YIG/Ta,” Physical Review B 87, 174417 (2013). https://doi.org/10.1103/PhysRevB.87.174417.

[26] C. O. Avci et al., “Unidirectional spin Hall magnetoresistance in ferromagnet/normal metal bilayers,” Physical Review B 91, 115116 (2015). https://doi.org/10.1103/PhysRevB.91.115116.

[27] Y.-T. Chen et al., “Theory of spin Hall magnetoresistance and related phenomena,” Journal of Physics: Condensed Matter 28, 103004 (2016). https://doi.org/10.1088/0953-8984/28/10/103004.

[28] J. E. Hirsch, “Spin Hall effect,” Physical Review Letters 83, 1834–1837 (1999). https://doi.org/10.1103/PhysRevLett.83.1834.

[29] M. I. Dyakonov and V. I. Perel, “Possibility of orienting electron spins with current,” JETP Letters 13, 467–469 (1971).

[30] M. Arana, M. Gamino, A. B. Oliveira, J. Holanda, A. Azevedo, S. M. Rezende, and R. L. Rodríguez-Suárez, “Unraveling intricate properties of exchange-coupled bilayers by means of broadband ferromagnetic resonance and spin pumping experiments,” Physical Review B 102 (10), 104405 (2020). https://doi.org/10.1103/PhysRevB.102.104405.

[31] I. A. Campbell, A. Fert, and O. Jaoul, “The spontaneous resistivity anisotropy in Ni-based alloys,” Journal of Physics C: Solid State Physics 3, 95–104 (1970). https://doi.org/10.1088/0022-3719/3/1/010.

[32] J. Holanda, O. Alves Santos, J. B. S. Mendes, and S. M. Rezende. Spin-to-charge conversion and interface-induced spin Hall magnetoresistance in yttrium iron garnet/metallic bilayers. Journal of Physics: Condensed Matter 33 (43), 435803 (2021). https://doi.org/10.1088/1361-648X/ac16f7.

[33] J. Holanda, H. Saglam, V. Karakas, Z. Zang, Y. Li, R. Divan, Y. Liu, O. Ozatay, V. Novosad, J. E. Pearson, A. Hoffmann, “Magnetic damping modulation in $IrMn_3/Ni_{80}Fe_{20}$ via the magnetic spin Hall effect,” Physical Review Letters 124, 087204 (2020). https://doi.org/10.1103/PhysRevLett.124.087204.

[34] Y. Tserkovnyak, A. Brataas, and G. E. W. Bauer, “Spin pumping and magnetization dynamics in metallic multilayers,” Reviews of Modern Physics 77, 1375–1421 (2005). https://doi.org/10.1103/RevModPhys.77.1375.

[35] B. D. Gutierrez-Reyna, Z. Zarhri, M. Sadoqi, M. Miniya, and O. Oubram, “Valley-spin transport and polarization in ferromagnetic silicene/germanene/ferromagnetic silicene junction,” Journal of Physics: Condensed Matter 38, 195502 (2026). https://doi.org/10.1088/1361-648X/ae6384.

[36] O. Oubram, “Gap engineering effects on transport and tunneling magnetoresistance properties in phosphorene ferromagnetic/normal/ferromagnetic junction,” Journal of Physics: Condensed Matter 36, 225302 (2024). https://doi.org/10.1088/1361-648X/ad2d22.

[37] W. W. G. Silva, A. J. C. Silva, A. de A. Dias, A. R. Rodrigues, and J. Holanda, “Unraveling the spin current hermiticity,” Journal of Materials Science 58, 12251–12257 (2023). https://doi.org/10.1007/s10853-023-08807-7.

[38] G. C. L. Silva, A. J. C. Silva, L. Hildever, M. A. Cavalcante, and J. Holanda, “Observing damped oscillations in the magnetic interactions in $Fe_3O_4$/PANI nanostructures,” Journal of Materials Science: Materials in Electronics 37, 529 (2026). https://doi.org/10.1007/s10854-026-16941-6.